\documentclass[11pt,a4paper]{article}
\usepackage[a4paper,margin=25mm]{geometry}
\usepackage[T1]{fontenc}
\usepackage{newtxtext,newtxmath}
\usepackage{amsmath}
\usepackage{graphicx}
\usepackage{booktabs,multirow}
\usepackage{siunitx}
\usepackage[table]{xcolor}
\usepackage[font=small,labelsep=period]{caption}
\usepackage[numbers,sort&compress]{natbib}
\usepackage{authblk}
\usepackage[colorlinks=true,linkcolor=black,citecolor=black,urlcolor=blue!60!black,breaklinks=true]{hyperref}
\usepackage{xurl}
\hypersetup{pdftitle={Low-damage femtosecond writing of efficient volume phase gratings in beta-BBO},
  pdfauthor={E. Aleksandravicius, G. Kontenis, I. Meskelaite, R. Budriunas, S. Rekstyte Paipuliene, S. Juodkazis, K. Staliunas, D. Gailevicius}}
\graphicspath{{figures/}}

\newenvironment{backmatter}{\par\small}{\par}
\newcommand{\bmsection}[1]{\par\medskip\noindent\textbf{#1.}\enspace}

\title{Low-damage femtosecond writing of efficient volume phase gratings in \texorpdfstring{$\beta$}{beta}-BBO}
\author[1]{Edvinas Aleksandravi\v{c}ius}
\author[1]{Gabrielius Kontenis}
\author[1]{Indr\.e Me\v{s}k\.elait\.e}
\author[1]{Rimantas Budriunas}
\author[1]{Sima Rek\v{s}tyt\.e Paipulien\.e}
\author[2]{Saulius Juodkazis}
\author[3,4]{Kestutis Staliunas}
\author[1,*]{Darius Gailevi\v{c}ius}
\affil[1]{Laser Research Center, Faculty of Physics, Vilnius University, Saul\.{e}tekio al.~10, LT-10223 Vilnius, Lithuania}
\affil[2]{Optical Sciences Centre, Swinburne University of Technology, Hawthorn, Victoria 3122, Australia}
\affil[3]{Departament de F\'{\i}sica i Enginyeria Nuclear, Universitat Polit\`ecnica de Catalunya (UPC), Colom 11, E-08222 Terrassa, Barcelona, Spain}
\affil[4]{Instituci\'o Catalana de Recerca i Estudis Avan\c{c}ats (ICREA), Passeig Lluis Companys 23, E-08010 Barcelona, Spain}
\affil[*]{\href{mailto:darius.gailevicius@ff.vu.lt}{darius.gailevicius@ff.vu.lt}}
\date{}

\begin{document}
\maketitle

\begin{abstract}
Femtosecond direct laser writing inside $\beta$-BaB\textsubscript{2}O\textsubscript{4} ($\beta$-BBO) is limited by cracking and scattering. Shortening the writing pulses from ${\sim}240$ to ${\sim}60$~fs at 1030~nm, with other parameters fixed, widens the processing window, the pulse-energy range of damage-free index modification, severalfold. The resulting gratings are uniform; their unequal first diffraction orders at normal incidence indicate modified zones longer than the focal depth. In second-harmonic generation, one first order contains about half the power obtained from an unwritten region. Pulse duration is thus a control parameter for crack-free structuring of $\beta$-BBO, a prerequisite for dispersion engineering inside nonlinear crystals.
\end{abstract}

\section{Introduction}
\label{sec:intro}

\begin{figure}[!t]
\centering
\includegraphics[width=\linewidth]{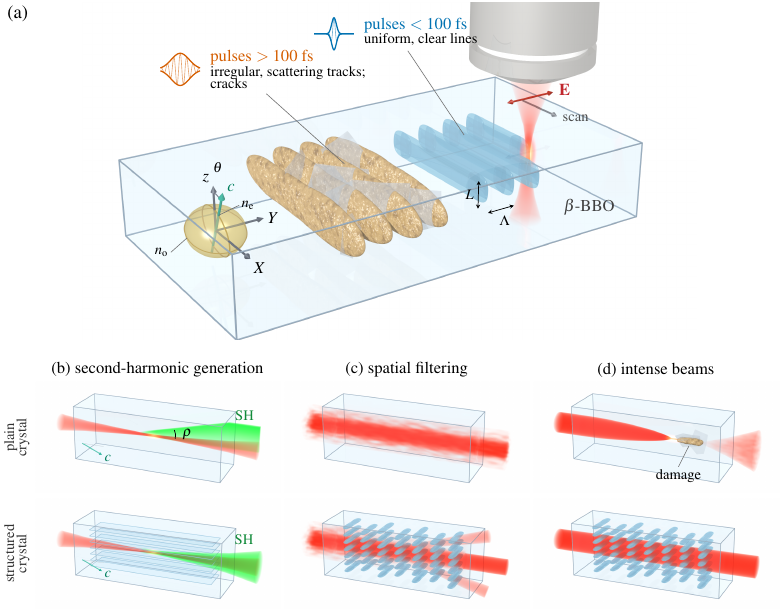}
\caption{(a) The problem addressed in this work (not to scale). $\mathbf{E}$: writing polarization, along $Y$; $\Lambda$: period; $L$: length of the modified zone along the beam axis $z$; $c$: optic axis; the birefringence of the index ellipsoid is exaggerated. (b)--(d) Applications that require such structures. (b) A transverse index grating is predicted to prevent the spatial walk-off (angle $\rho$, exaggerated) that separates the second harmonic (SH) from the fundamental~\cite{Aleksandravicius2026PRA}. (c) Photonic crystal of Laue geometry, with grating layers stacked along the beam~\cite{Gailevicius2019OL}. (d) Such a photonic crystal counteracts the self-focusing and collapse of an intense beam, as demonstrated in glass~\cite{Aleksandravicius2025OE}.}
\label{fig:problem}
\end{figure}

Femtosecond direct laser writing is an established technique for fabricating photonic structures of low refractive-index contrast in glasses and, increasingly, in nonlinear optical crystals~\cite{Chen2014Review,LiKongChen2022}. Among these, $\beta$-BaB\textsubscript{2}O\textsubscript{4} ($\beta$-BBO) is widely used for frequency conversion because of its wide ultraviolet transparency, large nonlinear coefficient, and high birefringence~\cite{Nikogosyan1991}. Gratings, mode filters, and photonic crystals inscribed directly inside $\beta$-BBO would integrate additional optical functions into nonlinear components. The crystal is, however, relatively soft, with a low fracture toughness and a strongly anisotropic thermal expansion~\cite{Eimerl1987,Nikogosyan1991}, which can favor residual stress and cracking around laser-written tracks (Sec.~\ref{sec:mech}). Figure~\ref{fig:problem}(a) illustrates the problem addressed here: lines written with pulses longer than 100~fs are irregular, scatter light, and crack at higher exposure (Secs.~\ref{sec:baseline} and~\ref{sec:micro}), whereas the applications considered below require uniform, crack-free index structures.

Defect-free processing of nonlinear crystals would make dispersion and nonlinearity control available inside the crystal itself. A periodic modulation of the refractive index changes the spatial (angular) dispersion, that is, the dependence of the longitudinal wave-vector component on the propagation direction. Here we refer to a sort of volumetric metastructures that are a special research interest of ours. In photonic crystals of Laue (long period) geometry, in which transverse grating layers are stacked along the propagation direction, this has been used for spatial filtering~\cite{Gailevicius2019OL} (Fig.~\ref{fig:problem}(c)) and for counteracting Kerr self-focusing~\cite{Aleksandravicius2024OLT,Aleksandravicius2025OE} (Fig.~\ref{fig:problem}(d)). In a birefringent nonlinear crystal, second-harmonic generation (SHG) with tightly focused beams is limited by spatial walk-off, the lateral drift of the extraordinary second-harmonic (SH) beam away from the fundamental. A nearly transverse index grating is predicted to remove the leading contribution of the walk-off while phase matching is recovered (Fig.~\ref{fig:problem}(b)), raising the conversion by a factor of a few~\cite{Aleksandravicius2026PRA}.

The index contrasts required by these schemes, of the order of $10^{-4}$--$10^{-3}$, are within reach of femtosecond laser writing~\cite{Aleksandravicius2026PRA}. The limiting condition is the quality of the structure: it must be uniform over the beam aperture, its losses must remain low over millimeter lengths, and the quadratic susceptibility must be preserved or modified in a controlled way~\cite{Aleksandravicius2026PRA}. A writing regime that gives crack-free, weakly scattering index structures is therefore a prerequisite for transferring these schemes to nonlinear crystals such as $\beta$-BBO (Sec.~\ref{sec:outlook}).

Femtosecond laser writing in the volume of $\beta$-BBO has so far been investigated mainly for waveguides. Planar and ridge waveguides have been produced by He$^+$ implantation, sometimes combined with femtosecond laser machining~\cite{Bakhouya2001,DeglInnocenti2006,Poberaj2009}. Depressed-cladding waveguides, in which an unmodified core is surrounded by laser-written tracks of lower refractive index, were first demonstrated in Nd:YAG~\cite{Okhrimchuk2005} and later in nonlinear crystals such as LiNbO$_{3}$~\cite{He2013} and BiB$_{3}$O$_{6}$~\cite{Jia2013}. In $\beta$-BBO, they were written with 120~fs pulses at 800~nm~\cite{Li2017BBO,LiKongChen2022} and with 250~fs pulses at 1030~nm followed by thermal annealing~\cite{Waidhas2025}. In these waveguides, the written tracks are low-index barriers; the guiding region itself is not modified.

Diffractive structures fabricated directly in $\beta$-BBO have so far mainly been surface-relief gratings, with first-order diffraction efficiencies of up to ${\sim}63\%$ and applications in second-harmonic and sum-frequency generation~\cite{LiSurface2007,Romero2008}. In LiNbO$_{3}$, femtosecond laser writing has also been used for periodic modification of the nonlinear susceptibility, including domain inversion and local erasure for nonlinear photonic crystals~\cite{Chen2016OL,Wei2018}, and for volume gratings supporting linear and nonlinear Bragg diffraction~\cite{Lai2023}. To our knowledge, however, volume phase gratings written directly inside $\beta$-BBO by femtosecond pulses have not been demonstrated. Here, a volume phase grating denotes a periodic modulation of the refractive index inside the crystal that changes the phase of the transmitted light with little absorption or scattering; its diffraction regime, thin or thick (Bragg), is examined in Sec.~\ref{sec:asym}.

Pulse duration affects the balance between refractive-index modification and structural damage. In fused silica, the threshold for nanograting formation depends strongly on pulse duration~\cite{Hnatovsky2005}, although the underlying processes vary considerably between materials~\cite{Richter2013}. Experiments and numerical modeling indicate an increasing contribution of impact ionization, in which carriers heated by the pulse generate further carriers, for longer pulses~\cite{Chimier2011}, while shorter pulses can produce less pronounced damage tracks at the same pulse energy~\cite{Chen2014Review}. In LiNbO$_{3}$, the refractive index at the focus increases without visible damage at low pulse energies, whereas higher pulse energies cause damage and stress~\cite{Thomson2006,Burghoff2007}, and the range of writing parameters for low-loss waveguides was described as relatively narrow~\cite{Nejadmalayeri2006}. There, pulses of about 100~fs and shorter left no permanent modification~\cite{Burghoff2007,Nejadmalayeri2006} (Sec.~\ref{sec:prev}). Shorter pulses are thus not advantageous in every crystal, and the dependence has to be established for each material.

Pulses of a few tens of femtoseconds have recently shown advantages for laser processing of diamond~\cite{Rybachuk2025}, metals~\cite{Bashir2020}, and bulk fused silica~\cite{Gribaudo2025}; at 1030~nm, they can be obtained by multipass-cell compression~\cite{Meskelaite2026}. For $\beta$-BBO, however, the available pulse-duration studies mainly concern the laser-induced damage threshold (LIDT): the damage fluence of anti-reflection (AR) coated $\beta$-BBO is about six times lower for 150~fs pulses than for picosecond pulses~\cite{Allenspacher2004} (Sec.~\ref{sec:window}), consistent with the general behavior of dielectrics~\cite{Stuart1996,Turcicova2022}. These measurements characterize the onset of damage, not the regime of useful refractive-index modification. In our preliminary experiments with 240~fs pulses, crack-free gratings were obtained only in a narrow range of pulse energies and with low diffraction efficiency (Sec.~\ref{sec:baseline}).

The LIDT alone does not determine the conditions for laser writing. We distinguish three pulse energies, $E_{\mathrm{perm}}<E_{\mathrm{u}}<E_{\mathrm{c}}$: the onset of permanent modification, the minimum energy for a useful refractive-index modulation, and the threshold for cracking and other destructive modifications. The processing window, the range of pulse energies between $E_{\mathrm{u}}$ and $E_{\mathrm{c}}$, is characterized by the ratio

\begin{equation}
  R(\tau) = \frac{E_{\mathrm{c}}(\tau)}{E_{\mathrm{u}}(\tau)},
  \label{eq:window}
\end{equation}

where $\tau$ is the pulse duration. It can widen for shorter pulses even if the damage threshold decreases, provided that $E_{\mathrm{u}}$ decreases faster than $E_{\mathrm{c}}$. Here, $E_{\mathrm{u}}$ is taken as the lowest pulse energy at which first-order diffraction is detected, and $E_{\mathrm{perm}}$ was not determined (Sec.~\ref{sec:de}).

Here, we compare single-layer phase gratings written inside $\beta$-BBO at 1030~nm with pulse durations of approximately 60 and 240~fs, with the other writing parameters fixed. We characterize them by optical microscopy, linear diffraction at 632.8~nm, and SHG in the structured crystal. SHG through the written region is a non-destructive test of whether the host lattice is modified without detriment to its nonlinear function; a direct analysis would require cleaving and polishing through the modified zones, and the release of residual stress could then fracture them or alter the lattice locally. The shorter pulses lower the onset energy and widen the processing window. The resulting gratings have a high first-order efficiency, and their order asymmetry at normal incidence indicates modified zones longer than the focal depth of the writing beam.

\section{Experimental}

\subsection{Source and pulse duration}

\begin{figure}[ht]
\centering
\includegraphics[width=\linewidth]{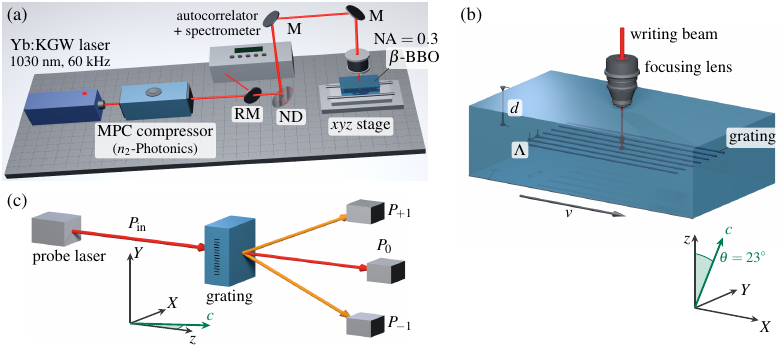}
\caption{Experimental setup. (a) Laser writing; MPC: multipass cell; RM: removable mirror for pulse characterization; M: mirror; ND: neutral-density filter. (b) Inscription of a single-layer grating of period $\Lambda$ at depth $d$ and scan speed $v$. The optic axis $c$ lies in the X--$z$ plane ($z$: surface normal); the lines are parallel (X gratings, shown) or perpendicular (Y gratings) to its projection onto the surface. (c) Diffraction measurement, with $\eta_{m}=P_{m}/P_{\mathrm{in}}$ for order $m$; the same geometry is used for the second harmonic generated in the crystal.}
\label{fig:setup}
\end{figure}

The gratings were written with a Yb:KGW laser (Carbide, Light Conversion) at 1030~nm and a repetition rate $f_{\mathrm{rep}}=60$~kHz, followed by a single-stage multipass-cell compressor (MIKS1\_S, $n_2$-Photonics GmbH; Fig.~\ref{fig:setup}(a)), as in Ref.~\cite{Aleksandravicius2025OE}. Pulse durations of $\tau\approx60$ and 240~fs were obtained by adjusting the chirp of the amplifier output before the multipass cell; the setup after the compressor, including the focusing optics and the alignment, was unchanged.

Pulse durations were measured with a scanning autocorrelator (Geco, Light Conversion) before the focusing lens, following Ref.~\cite{Meskelaite2026}; for routine measurements, it was connected through a removable mirror (RM in Fig.~\ref{fig:setup}(a)). In Ref.~\cite{Meskelaite2026}, the acoustic signal of the air breakdown at the focus served for this system as a relative monitor of the pulse duration, calibrated against the autocorrelator. The group-delay dispersion of the 200~\si{\micro\meter} of $\beta$-BBO above the writing plane, approximately 9~fs$^{2}$ at 1030~nm, is negligible for the 60~fs pulses, which about 600~fs$^{2}$ would lengthen by 10\%.

The pulse energy, $E_{\mathrm{p}}=P_{\mathrm{avg}}/f_{\mathrm{rep}}$ with $P_{\mathrm{avg}}$ the average power before the sample, was adjusted with a reflective neutral-density (ND) filter, which adds no dispersion, and calibrated over the full range.

\subsection{Inscription}
\label{sec:inscription}

Gratings were inscribed inside $8\times8\times2$~mm$^{3}$ $\beta$-BBO crystals with cut angles $\theta=23^\circ$ and $\Phi=90^\circ$. An aspheric lens ($\mathrm{NA}=0.3$) focused the writing beam at a depth $d=200$~\si{\micro\meter} below the surface (Fig.~\ref{fig:setup}(b)). The focal waist is estimated as $w_{0}\approx1.1$~\si{\micro\meter} and the confocal parameter inside the crystal as ${\approx}12$~\si{\micro\meter}, neglecting aberrations and nonlinear propagation. Each grating was a single layer of parallel lines in a plane perpendicular to the writing beam, with a period $\Lambda=4$~\si{\micro\meter} and an area of $200\times200$~\si{\micro\meter}$^{2}$. The sample was translated at a speed $v=1$~mm/s (approximately 60 pulses per micrometer), with one pass per line.

Two grating orientations were investigated: X, with the lines parallel to the projection of the optic axis onto the surface, and Y, with the lines perpendicular to it. The orientation of the optic axis was taken from the supplier's specifications. The writing beam was linearly polarized along Y, that is, as an ordinary wave for the optic axis in the X--$z$ plane. This avoids spatial walk-off of the writing beam and the additional, axially displaced focus of an extraordinary polarization component~\cite{Waidhas2025}. The writing polarization was thus perpendicular to the scan direction for X gratings and parallel to it for Y gratings (Sec.~\ref{sec:aniso}).

The pulse energy ranged from 0.05 to 2.01~\si{\micro\joule}; the nine gratings written at 0.20--2.01~\si{\micro\joule} were also examined by microscopy and used for the SHG measurements.

\subsection{Diffraction read-out}
\label{sec:readout}

Transmission diffraction was measured with a HeNe laser (wavelength $\lambda_{\mathrm{pr}}=632.8$~nm; Fig.~\ref{fig:setup}(c)). The probe beam propagated along the axis of the writing beam, normal to the crystal surface, which corresponds to normal incidence on a nominally unslanted transmission grating. It was weakly focused, so that it passed through the 200~\si{\micro\meter} aperture of a single grating; the incident power at the grating aperture was $P_{\mathrm{in}}=8.37$~mW.

The diffraction efficiency of order $m$ is $\eta_m=P_m/P_{\mathrm{in}}$, with $P_m$ the power measured in that order; both first orders ($m=\pm1$) were measured. Because $\eta_m$ is normalized to the incident power, it includes the losses by Fresnel reflection and absorption in the crystal.

\subsection{Second-harmonic read-out}
\label{sec:shg_methods}

To test, without sectioning the sample, whether the structured crystal retains its nonlinear function, we performed type-I SHG, in which two ordinary-polarized fundamental photons generate one extraordinary-polarized SH photon (o+o$\rightarrow$e), with 240~fs pulses at 1030~nm in the same crystal, generating light at 515~nm. The fundamental beam was taken from the same laser, with the repetition rate reduced to 5~kHz by a pulse picker; its average power was 48~mW (9.6~\si{\micro\joule} per pulse). It was polarized along the ordinary direction with a Glan polarizer and focused with a 150~mm lens placed 152~mm before the crystal, where its diameter was approximately 55~\si{\micro\meter}.

The crystal was rotated by ${\sim}2^\circ$ from normal incidence to maximize the SH output. In an unwritten region, the SH power was $P_{\mathrm{ref}}=10.9$~mW (conversion efficiency 22.7\%). The fundamental was removed with a short-pass filter, and the zero- and first-order SH powers were measured 100~mm behind the crystal.

We define the relative SH power in diffraction order $m$ as $\eta_m^{\mathrm{SH}}=P_m/P_{\mathrm{ref}}$, with $P_m$ here the SH power measured in that order. In a written region, the grating acts on the fundamental as well as on the SH: the fundamental is partly diffracted or scattered, which can change the amount of SH generated, and the generated SH is itself diffracted. Only the SH power leaving the crystal in each order is measured, so that the SH power generated in a written region is not known, and $\eta^{\mathrm{SH}}_m$ is not the diffraction efficiency of the grating for the SH. Because the modified layer is a small fraction of the crystal length, the measurement also does not determine the quadratic susceptibility inside the written lines; it tests the crystal as a whole, including the regions between and around the lines. The experimental parameters are summarized in Table~\ref{tab:params}.

\begin{table}[t]
\centering
\caption{Experimental parameters.}
\label{tab:params}
\small
\setlength{\tabcolsep}{4.5pt}%
\begin{tabular}{@{}ll@{\hspace{1.6em}}ll@{}}
\toprule
\multicolumn{2}{@{}l}{\textit{Laser writing}} & \multicolumn{2}{@{}l@{}}{\textit{Gratings}} \\
\cmidrule(r{0.8em}){1-2}\cmidrule{3-4}
Wavelength                             & 1030~nm                                      & Period, $\Lambda$  & 4~\si{\micro\meter} \\
Repetition rate, $f_{\mathrm{rep}}$    & 60~kHz                                       & Structure          & Single layer \\
Pulse duration, $\tau$                 & ${\sim}60$ and ${\sim}240$~fs                & Area               & $200\times200$~\si{\micro\meter}$^2$ \\
Pulse energy, $E_{\mathrm{p}}$         & 0.05--2.01~\si{\micro\joule}                 & \multicolumn{2}{@{}l@{}}{\textit{Optical characterization}} \\
\cmidrule{3-4}
Focusing aspheric lens                 & 7.5~mm, $\mathrm{NA}=0.3$                    & Linear diffraction & 632.8~nm (HeNe), 8.37~mW \\
Writing depth, $d$                     & 200~\si{\micro\meter}                        & SHG fundamental    & 1030~nm, 9.6~\si{\micro\joule}, 5~kHz \\
Scan speed, $v$                        & 1~mm/s (${\sim}60$ pulses/\si{\micro\meter}) & SHG configuration  & Type I, 1030\,$\rightarrow$\,515~nm \\
Polarization                           & Linear, along Y (ordinary)                   & & \\
\bottomrule
\end{tabular}
\end{table}

\section{Results}

\subsection{Preliminary experiments with 240~fs pulses}
\label{sec:baseline}

\begin{figure}[t]
\centering
\includegraphics[width=1.0\linewidth]{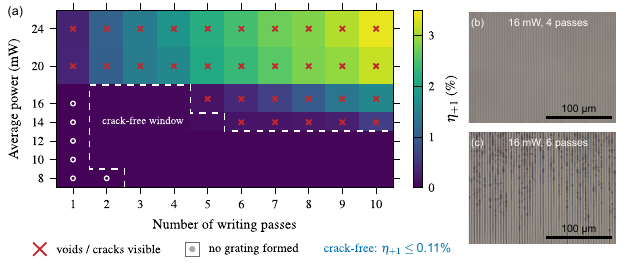}
\caption{(a) $\eta_{+1}$ of gratings written with 240~fs pulses ($f_{\mathrm{rep}}=50$~kHz, $v=5$~mm/s) versus $P_{\mathrm{avg}}$ and $N$. The dashed line bounds the crack-free window. (b), (c) Micrographs of a uniform and a damaged grating.}
\label{fig:map}
\end{figure}

Figure~\ref{fig:map} shows our preliminary, unpublished experiments on $\beta$-BBO with 240~fs pulses taken directly from the same laser, without the multipass-cell compressor, at $f_{\mathrm{rep}}=50$~kHz ($E_{\mathrm{p}}=0.2$~\si{\micro\joule} for $P_{\mathrm{avg}}=10$~mW), $v=5$~mm/s, and $\Lambda=4$~\si{\micro\meter}, with the same HeNe probe. The pulse energy and the number of writing passes $N$ were varied independently. Because the writing conditions differ from those of the main experiments, these results serve only as a qualitative reference.

Three regimes can be distinguished. Up to 0.32~\si{\micro\joule} with $N=1$, and at 0.16~\si{\micro\joule} with $N\leq2$, no measurable grating was formed ($\eta_{+1}\leq0.02\%$, the background level). With more passes at 0.16--0.24~\si{\micro\joule}, and at 0.28 and 0.32~\si{\micro\joule} with $N\leq5$ and $N\leq4$, respectively, uniform gratings without visible cracks were obtained (Fig.~\ref{fig:map}(b)), but with $\eta_{+1}\leq0.11\%$ (reached at 0.28~\si{\micro\joule} with $N=5$). At higher energies or more passes, voids and microcracks appeared (Fig.~\ref{fig:map}(c)); the highest efficiency, 3.39\% at 0.48~\si{\micro\joule} with $N=10$, belonged to a severely damaged structure.

For 240~fs pulses, crack-free gratings were thus obtained only in a narrow range of pulse energies, and higher diffraction efficiencies were accompanied by damage, which motivated the investigation of shorter pulses.

\subsection{Morphology}
\label{sec:micro}

\begin{figure*}[t]
  \centering
  \includegraphics[width=\textwidth]{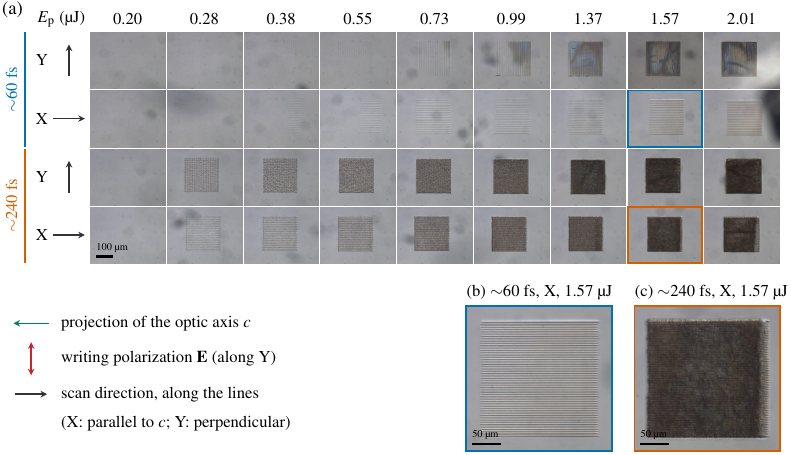}
  \caption{(a) Bright-field transmission micrographs of the gratings. (b), (c) Enlarged views of the gratings framed in (a). The scale bars follow from $\Lambda$.}
  \label{fig:micro}
\end{figure*}

Figure~\ref{fig:micro} compares the gratings written with 60 and 240~fs pulses. For 240~fs pulses, the gratings of both orientations become dark and irregular above 0.28~\si{\micro\joule}, with increasing contrast at higher energies (Fig.~\ref{fig:micro}(c)), which suggests substantial scattering from the modified regions.

In contrast, the 60~fs X gratings remain weakly visible and relatively uniform (Fig.~\ref{fig:micro}(b)), without observable cracks, up to the highest energy of 2.01~\si{\micro\joule}. At 0.20--0.28~\si{\micro\joule}, they are barely visible, although $\eta_{+1}$ already reaches 3--5\% (Sec.~\ref{sec:de}), as expected for a predominantly phase-modulating structure. The 60~fs Y gratings become visible at approximately 0.55~\si{\micro\joule}, develop irregularities around 0.99~\si{\micro\joule}, and show cracks from 1.37~\si{\micro\joule}.

\subsection{Diffraction efficiency versus pulse energy}
\label{sec:de}

\begin{figure*}[ht]
  \centering
  \includegraphics[width=\textwidth]{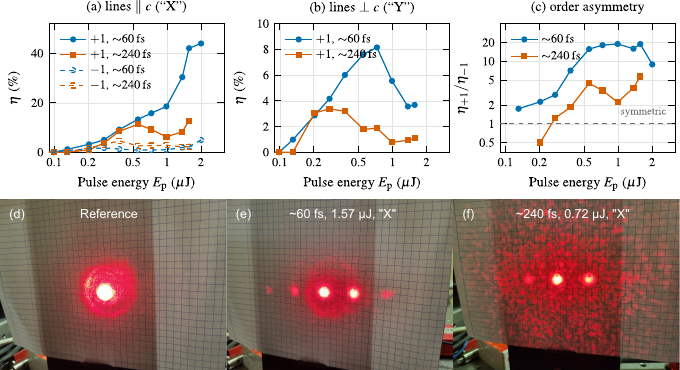}
  \caption{$\eta_{\pm1}$ at normal incidence of (a) X and (b) Y gratings and (c) the ratio $\eta_{+1}/\eta_{-1}$ of the X gratings, versus $E_{\mathrm{p}}$. (d)--(f) Far-field patterns of the probe beam; (d): no grating.}
  \label{fig:de}
\end{figure*}

Figure~\ref{fig:de}(a) shows the first-order diffraction efficiencies of the X gratings. For 60~fs pulses, $\eta_{+1}$ increases monotonically over the whole energy range and reaches 44.0\% at $E_{\mathrm{p}}=2.01$~\si{\micro\joule}, where the two first orders together contain 48.9\%. For 240~fs pulses, the maximum is only 12.8\%, and the dependence is non-monotonic: $\eta_{+1}$ increases to 11.3\% at 0.55~\si{\micro\joule}, decreases to 6.2\% at 0.99~\si{\micro\joule}, and partially recovers at higher energies. The decrease is consistent with increasing scattering losses, as suggested by the darkening of the gratings (Fig.~\ref{fig:micro}) and by the speckle in the far field of the probe beam (Fig.~\ref{fig:de}(f)); the partial recovery is not explained by the micrographs. At equal pulse energies between 0.99 and 1.57~\si{\micro\joule}, $\eta_{+1}$ is three to four times higher for 60~fs than for 240~fs pulses; the ratio of the maxima is 3.4.

Measurable diffraction sets in at lower pulse energies for the shorter pulses. The first order was detected at 0.131~\si{\micro\joule} but not at 0.099~\si{\micro\joule} for 60~fs pulses, and at 0.204~\si{\micro\joule} but not at 0.131~\si{\micro\joule} for 240~fs pulses. Taking $E_{\mathrm{u}}$ as the midpoint of each interval, with half its width as the uncertainty, gives $E_{\mathrm{u}}=(0.115\pm0.016)$~\si{\micro\joule} for 60~fs and $(0.168\pm0.037)$~\si{\micro\joule} for 240~fs pulses; the uncertainties thus reflect the discrete sampling of pulse energies, not statistical variations. The onset energy is approximately 32\% lower for 60~fs pulses, whereas their nominal peak intensity at the onset, approximately $1\times10^{14}$~W/cm$^{2}$ for the focal waist of Sec.~\ref{sec:inscription}, is about three times that of the 240~fs pulses ($3\times10^{13}$~W/cm$^{2}$).

We estimate the processing window from the interval over which $\eta_{+1}$ increases monotonically without visible damage. Its upper limit $E_{\mathrm{max}}$ serves as the experimental estimate of $E_{\mathrm{c}}$ (a lower bound where the limit was not reached), and $R_{\mathrm{use}}=E_{\mathrm{max}}/E_{\mathrm{u}}$ as that of the ratio $R$ of Eq.~(\ref{eq:window}). For 240~fs pulses, the interval is 0.168--0.63~\si{\micro\joule}, giving $R_{\mathrm{use}}\approx3.8$. For 60~fs pulses, the limit was not reached at 2.01~\si{\micro\joule}, giving $R_{\mathrm{use}}\geq17.5$. With the onsets at the midpoints of their intervals, $R_{\mathrm{use}}$ is thus at least 4.6 times larger for 60~fs pulses; for the least favorable combination of the sampling intervals (the two onsets, and 0.55--0.73~\si{\micro\joule} for the turnover of the 240~fs efficiency), it is at least 2.7 times larger.

\subsection{Second-harmonic generation through the written structures}
\label{sec:shg}

\begin{figure*}[ht]
  \centering
  \includegraphics[width=0.8\textwidth]{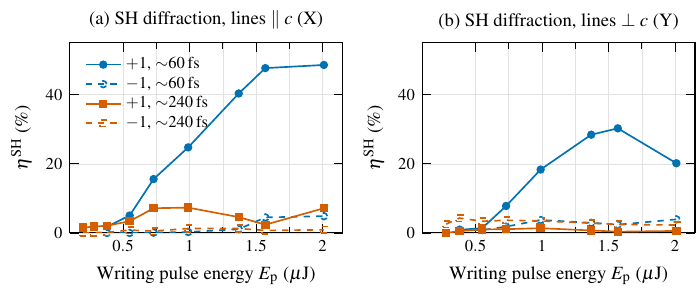}
  \caption{Relative SH powers $\eta^{\mathrm{SH}}_{\pm1}$ in the first diffraction orders of (a) X and (b) Y gratings versus the writing pulse energy $E_{\mathrm{p}}$.}
  \label{fig:shg}
\end{figure*}

Figure~\ref{fig:shg} shows the relative SH powers in the first diffraction orders. For the 60~fs X gratings, $\eta^{\mathrm{SH}}_{+1}$ increases with the writing energy and reaches 48.6\% at 2.01~\si{\micro\joule}, where the zero order contains $\eta^{\mathrm{SH}}_{0}=50.5\%$; the two orders thus have nearly equal powers. For the 60~fs Y gratings, $\eta^{\mathrm{SH}}_{+1}$ reaches 30.3\% at 1.57~\si{\micro\joule} and decreases to 20.2\% at 2.01~\si{\micro\joule}, consistent with the onset of cracks (Fig.~\ref{fig:micro}).

\begin{figure}[ht]
  \centering
  \includegraphics[width=0.8\linewidth]{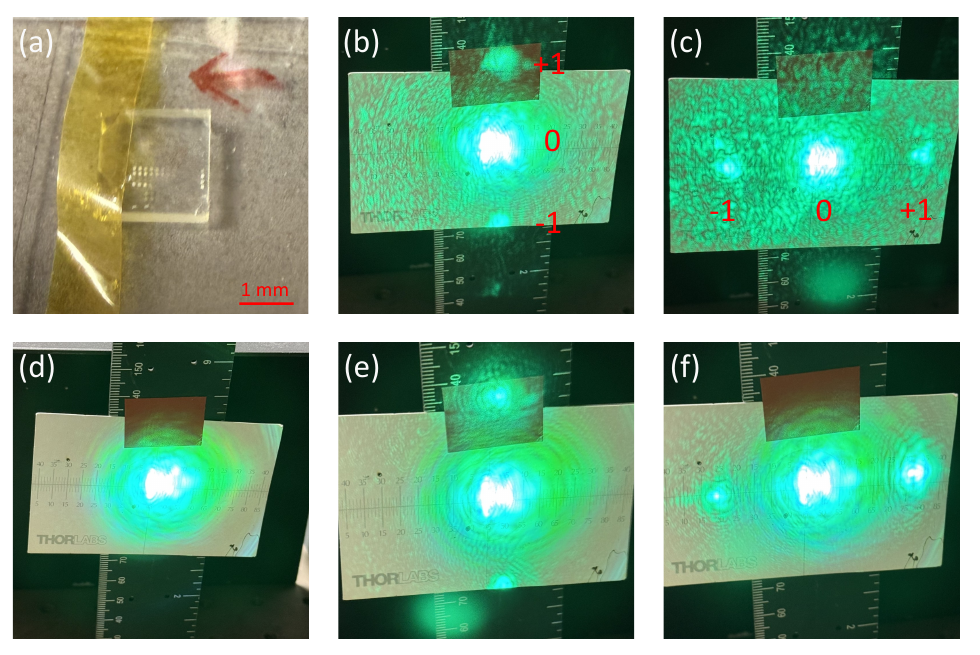}
  \caption{(a) Photograph of the structured crystal. (b)--(f) Far-field SH patterns on a screen 230~mm behind the crystal: (b) 240~fs, X; (c) 240~fs, Y; (d) unwritten region; (e) 60~fs, X; (f) 60~fs, Y. Images taken from structures written with 2.01~\si{\micro\joule} pulse energy.}
  \label{fig:farfield}
\end{figure}

For 240~fs pulses, $\eta^{\mathrm{SH}}_{\pm1}$ does not exceed 7.3\%, and $\eta^{\mathrm{SH}}_{0}$ decreases to 17--18\% at 2.01~\si{\micro\joule} for both orientations. This decrease is not offset by the first-order powers, which suggests substantial scattering losses, reduced SH generation, or both. The far-field patterns support this (Fig.~\ref{fig:farfield}): the 240~fs gratings produce diffraction orders on a speckled background, whereas the 60~fs gratings show well-defined orders with little visible speckle, at the same diffraction angles. For the 60~fs gratings, phase-matched SHG thus persists through the structured region; damage extending beyond the written lines would lower the SH power in the orders and add scattered light, as observed for the 240~fs gratings.

As in the HeNe measurements (Fig.~\ref{fig:de}(c); Sec.~\ref{sec:asym}), the $+1$ order is strongly preferred: $\eta^{\mathrm{SH}}_{+1}/\eta^{\mathrm{SH}}_{-1}$ reaches approximately 10 at the highest writing energies. The X and Y gratings are compared for the two read-outs in Sec.~\ref{sec:aniso}.

\subsection{Order asymmetry and grating regime}
\label{sec:asym}

The modification of each line extends along the axis of the writing beam over an effective length $L$. Whether a grating operates in the thin (Raman--Nath) or the thick (Bragg) regime is characterized by the Klein--Cook parameter~\cite{KleinCook1967},

\begin{equation}
Q_{\mathrm{KC}}=\frac{2\pi\lambda_{\mathrm{pr}}L}{n\Lambda^{2}},
\label{eq:KC}
\end{equation}

where $\lambda_{\mathrm{pr}}$ is the probe wavelength, $n$ is the refractive index, and $\Lambda$ is the grating period; $Q_{\mathrm{KC}}\gtrsim10$ generally indicates the Bragg regime. With $L$ equal to the estimated confocal parameter (${\approx}12$~\si{\micro\meter}), $Q_{\mathrm{KC}}\approx1.8$, which would suggest a thin grating.

Two observations are, however, not compatible with a thin, symmetric grating. First, $\eta_{+1}=44.0\%$ exceeds the maximum first-order efficiencies of ideal thin symmetric phase gratings, 33.9\% for a sinusoidal and 40.5\% for a binary profile~\cite{Meshalkin2020}. Second, the first orders are strongly unequal (Fig.~\ref{fig:de}(c)): $\eta_{+1}/\eta_{-1}$ reaches 18.9, remains above 15 between 0.55 and 1.57~\si{\micro\joule}, and is 8.9 at 2.01~\si{\micro\joule}. In the far field (Fig.~\ref{fig:de}(e)), the zero and $+1$ orders appear with comparable brightness, the $-1$ order is weak, and faint second orders are visible on both sides.

This inequality is a property of the written structure. At normal incidence (Sec.~\ref{sec:readout}), a grating that is unslanted and symmetric about the center of each line diffracts equally into both first orders, whatever its thickness; the weak convergence of the probe beam does not change this. The modified zones are therefore inclined with respect to the probe beam, or their index profile across the line is asymmetric; a deviation of the incidence from the normal would act like an inclination. The SH measurements show a similar preference for the $+1$ order, which is not caused by the rotation of the crystal for phase matching (Sec.~\ref{sec:shg_methods}): for the X gratings, the rotation tilts the beam along the lines and leaves the incidence in the diffraction plane normal. The asymmetry is considerably weaker for the 240~fs gratings ($\eta_{+1}/\eta_{-1}\leq5.7$).

The measured efficiencies also give an estimate of $L$. We modeled the grating as a sinusoidal index modulation of amplitude $\Delta n$ and length $L$, inclined by an angle $\psi$ to the probe beam, and solved the coupled-wave equations for its diffraction orders (Appendix~\ref{app:cw}). Without inclination, the first orders are equal and do not exceed 39\%. With inclinations between $\theta_{\mathrm{B}}/2$ and $\theta_{\mathrm{B}}$, where $\theta_{\mathrm{B}}=\lambda_{\mathrm{pr}}/(2n\Lambda)\approx2.7^\circ$ is the internal Bragg angle, the model reproduces every pair ($\eta_{+1}$, $\eta_{-1}$) measured for the 60~fs X gratings. The zones are then 16--23~\si{\micro\meter} long at the onset and 30--45~\si{\micro\meter} long at 0.55~\si{\micro\joule} and above, two to four times the estimated confocal parameter; nonlinear propagation during writing is a possible cause (Sec.~\ref{sec:nlprop}).

In this model, $\Delta n\approx(5$--$6)\times10^{-3}$ at 2.01~\si{\micro\joule}, comparable to the index changes of $5.3$--$6.8\times10^{-3}$ reported for femtosecond-written cladding structures in $\beta$-BBO~\cite{Li2017BBO}. A thin grating with an asymmetric index profile leads to the same conclusion about the length: unless the zones are at least 40~\si{\micro\meter} long, it requires an index change several times larger than these values (Appendix~\ref{app:cw}).

For these lengths, $Q_{\mathrm{KC}}\approx4.5$--$6.8$ ($Q_{\mathrm{KC}}=10$ would require $L\approx67$~\si{\micro\meter}): the gratings operate between the thin and the Bragg regime, where several orders are coupled. The two-wave relation of Kogelnik~\cite{Kogelnik1969}, $\eta=\sin^{2}(\pi\Delta nL/\lambda_{\mathrm{pr}})$, which holds in the Bragg regime at Bragg incidence, gives $\Delta nL\approx158$~nm for $\eta_{+1}=44.0\%$ (50.1\% inside the crystal), below the 175--205~nm of the model.

These values are estimates: the model assumes a sinusoidal, lossless index modulation, and the length, inclination, and index profile of the zones were not measured. Side-view imaging of the zones, the dependence of the diffraction on the incidence angle, and a rotation of the sample by $180^\circ$ about the beam axis, which exchanges the two first orders if the asymmetry belongs to the structure, would distinguish between the cases considered here.

\subsection{Line orientation and writing polarization}
\label{sec:aniso}

For the HeNe probe, X gratings are considerably more efficient than Y gratings (Fig.~\ref{fig:de}(a,b)). The 60~fs Y gratings reach $\eta_{+1}=8.1\%$ at 0.73~\si{\micro\joule} and decline at higher energies, and the 240~fs Y gratings reach 3.4\%; the 60~fs X gratings thus reach 5.4 times the maximum of the Y gratings.

This difference cannot be attributed to crystallographic anisotropy alone. With the writing polarization fixed along Y, the line orientation also changes the polarization relative to the scan direction: perpendicular for X and parallel for Y gratings. The latter configuration produced more damage and a narrower processing window in the earlier long-pulse experiments. The read-out polarization may also contribute: for the extraordinary-polarized SH, the ratio of the maximum relative powers for X and Y gratings is only 1.6 (48.6\% against 30.3\%, Sec.~\ref{sec:shg}), although this comparison also involves a different wavelength and a nonlinear generation process.

In summary, the 60~fs Y gratings develop cracks at lower writing energies, consistent with the earlier decrease of their diffraction efficiency, and X gratings give higher first-order efficiencies for both pulse durations and both read-outs. Measurements with both writing polarizations and with ordinary and extraordinary probe polarizations would separate the effects of crystal orientation, writing polarization, and read-out polarization.

\section{Discussion}
\label{sec:disc}

\subsection{Pulse-duration dependence of the processing window}
\label{sec:window}

The main advantage of 60~fs pulses is a wider range of writing energies over which efficient gratings are produced without visible cracking (Table~\ref{tab:summary}). This does not mean that shorter pulses raise the damage threshold of $\beta$-BBO: the damage fluence of AR-coated $\beta$-BBO at 775~nm increases from 0.3~J/cm$^2$ at 150~fs to 1.9~J/cm$^2$ at 3~ps~\cite{Allenspacher2004}, as is general for dielectrics~\cite{Stuart1996}. These values concern surface damage under different irradiation conditions and cannot be compared directly with our bulk thresholds; our measurements characterize the processing window, expressed by $R_{\mathrm{use}}$, not the intrinsic damage threshold. A similar qualitative advantage of shorter pulses for bulk modification has been reported in fused silica~\cite{Gribaudo2025}.

\begin{table}[t]
\centering
\caption{Comparison of the two pulse durations (X gratings unless indicated; $\Delta nL$ from the model of Appendix~\ref{app:cw}).}
\label{tab:summary}
\small
\setlength{\tabcolsep}{4.5pt}%
\begin{tabular}{@{}lcc@{\hspace{1.6em}}lcc@{}}
\toprule
 & 60~fs & 240~fs & & 60~fs & 240~fs \\
\cmidrule(r{0.8em}){1-3}\cmidrule{4-6}
$E_{\mathrm{u}}$ (\si{\micro\joule})   & $0.115\pm0.016$ & $0.168\pm0.037$ & $\Delta nL$ at peak $\eta_{+1}$ (nm)             & 175--205 & 80--90 \\
$E_{\mathrm{max}}$ (\si{\micro\joule}) & $\geq2.01$      & $\approx0.63$   & Peak $\eta^{\mathrm{SH}}_{+1}$                   & $48.6\%$ & $7.3\%$ \\
$R_{\mathrm{use}}$                     & $\geq17.5$      & $\approx3.8$    & $\eta^{\mathrm{SH}}_{0}$ at 2.01~\si{\micro\joule} & $50.5\%$ & $18.3\%$ \\
Peak $\eta_{+1}$                      & $44.0\%$        & $12.8\%$        & Peak $\eta_{+1}$, Y gratings                    & $8.1\%$ & $3.4\%$ \\
Max.\ $\eta_{+1}/\eta_{-1}$           & $18.9$          & $5.7$           & & & \\
\bottomrule
\end{tabular}
\end{table}

A possible explanation involves the nonlinear excitation of electrons and the subsequent deposition of energy. The band gap of $\beta$-BBO is approximately 6.43~eV~\cite{French1991} and the photon energy at 1030~nm is 1.20~eV, so that at least $K=6$ photons are needed for multiphoton excitation across the gap. In the perturbative limit, the initial carrier density scales as $N_{\mathrm{seed}}\propto F^K\tau^{1-K}$, where $F$ is the fluence and $\tau$ the pulse duration. This scaling favors shorter pulses, but it cannot be applied quantitatively at the intensities used here, where tunneling, carrier multiplication, plasma effects, and nonlinear propagation may become important.

The measured onset energy decreases by a factor of about 1.5 between 240 and 60~fs (between 1.0 and 2.1 for the sampling intervals of Sec.~\ref{sec:de}). For an equal carrier density, the scaling above gives an onset fluence proportional to $\tau^{(K-1)/K}$, a factor of about 3.2. The measured dependence is thus much weaker: multiphoton excitation alone does not describe the writing process.

The evolution of the excited carriers may also depend on the pulse duration. With longer pulses, more time is available for carrier heating and multiplication during the pulse~\cite{Chimier2011}, which could increase the energy deposition and the extent of damage, consistent with the irregular tracks, increased scattering, and non-monotonic diffraction efficiency observed for 240~fs pulses. The present measurements do not determine the relative contributions of carrier excitation, heating, and mechanical damage.

\subsection{Nonlinear propagation and modification length}
\label{sec:nlprop}

Shorter pulses also have higher peak powers at the same pulse energy. For 60~fs pulses, the nominal peak power $E_{\mathrm{p}}/\tau$, which does not account for the temporal pulse shape, is approximately 1.9~MW at the writing onset and 33~MW at 2.01~\si{\micro\joule}. The critical power of self-focusing, $P_{\mathrm{cr}}=3.77\lambda^{2}/(8\pi n_{0}n_{2})$~\cite{Marburger1975}, where $\lambda$ is the wavelength and $n_{0}$ and $n_{2}$ are the linear and nonlinear refractive indices, is approximately 2~MW in $\beta$-BBO at 1030~nm for $n_{2}\approx4.9\times10^{-20}$~m$^{2}$/W~\cite{Bache2013}. The 60~fs pulses thus reach $P_{\mathrm{cr}}$ near the writing onset and exceed it more than tenfold at the highest energy, whereas the 240~fs pulses remain near or below $P_{\mathrm{cr}}$ in their processing window.

Above $P_{\mathrm{cr}}$, nonlinear propagation may influence the focal intensity distribution: the Kerr nonlinearity focuses the beam before the geometrical focus (self-focusing), the generated electron plasma defocuses it, and the peak intensity is thereby limited (intensity clamping). These effects can extend the energy deposition along the beam axis. The diffraction data are consistent with such an elongation: in the model of Sec.~\ref{sec:asym}, the modified zones are longer than the confocal parameter, increasingly so at higher pulse energies, and at equal pulse energy below 0.55~\si{\micro\joule} they are shorter for the 240~fs gratings (Appendix~\ref{app:cw}). Since neither the modification length nor the propagation was measured directly, this connection remains a hypothesis, to be tested by the measurements proposed in Sec.~\ref{sec:asym}.

The writing beam also generates SH, which the estimates above do not include; green light was observed during writing. This is expected: the writing beam is ordinary-polarized and propagates within about $1^\circ$ of the direction of type-I phase matching (Sec.~\ref{sec:shg_methods}), so that the coherence length of SHG exceeds the confocal parameter over the whole focusing cone, for both pulse durations. Two consequences follow. First, three photons at 515~nm suffice to bridge the band gap, so that the excitation need not be of sixth order (Sec.~\ref{sec:window}). Second, close to phase matching, the nonlinear refraction of the fundamental is not described by the electronic Kerr index alone~\cite{Bache2013}, so that the comparison with $P_{\mathrm{cr}}$ is an order-of-magnitude estimate. The contribution of the SH to the excitation and to the propagation was not measured.

\subsection{Mechanical and thermal properties of \texorpdfstring{$\beta$}{beta}-BBO}
\label{sec:mech}

The mechanical and thermal properties of $\beta$-BBO make bulk laser writing challenging. The crystal is relatively soft, with a Mohs hardness of 4~\cite{Nikogosyan1991} and a fracture toughness of 0.15~MPa\,m$^{1/2}$~\cite{Eimerl1987}, and cleavage cracks perpendicular to the $c$ axis were observed in a grown crystal~\cite{Eimerl1987}. Its thermal expansion is strongly anisotropic ($36\times10^{-6}$~K$^{-1}$ along the $c$ axis and $4\times10^{-6}$~K$^{-1}$ perpendicular to it~\cite{Eimerl1987}), and it transforms to the centrosymmetric $\alpha$ phase at 900--925~$^{\circ}$C, below its melting point of 1095~$^{\circ}$C~\cite{Nikogosyan1991,Eimerl1987}. Under uniform heating of a thin plate, $\beta$-BBO was nevertheless found more resistant to thermal fracture than other nonlinear crystals~\cite{Eimerl1987}; the stress around a laser-written track, where each pulse heats a micrometer-sized volume, is another loading case.

The thermal conductivity determines how fast the focal volume cools in the 16.7~\si{\micro\second} between pulses. Two measurements have been reported: 0.08 and 0.8~W\,m$^{-1}$\,K$^{-1}$ perpendicular and parallel to the $c$ axis~\cite{Eimerl1987} and, later, 1.2 and 1.6~W\,m$^{-1}$\,K$^{-1}$ ($\pm10\%$)~\cite{Beasley1994}. With a volumetric heat capacity of 1.9~J\,cm$^{-3}$\,K$^{-1}$~\cite{NewlightBBO}, the thermal diffusion time across the focal waist, $w_{0}^{2}/(4D)$ with $D$ the thermal diffusivity, is 0.4--0.5~\si{\micro\second} for the later values, and approximately 7~\si{\micro\second} perpendicular to the $c$ axis and 0.7~\si{\micro\second} along it for the earlier ones, for which a contribution of pulse-to-pulse heat accumulation cannot be excluded. In addition, with approximately 60 overlapping pulses per micrometer, cumulative effects not related to heat are possible, such as the accumulation of laser-induced defects reported for other dielectrics~\cite{Rosenfeld1999}.

These properties may favor anisotropic residual stresses around the written tracks, so that the processing window can be limited by cracking and scattering rather than by the onset of optical modification. The advantage of shorter pulses may then arise from a useful refractive-index modulation at lower pulse energy, without visible damage over a wider energy range. This is consistent with the earlier cracking and decrease in diffraction efficiency of the Y gratings, for which the roles of crystal anisotropy and writing polarization are not separated (Sec.~\ref{sec:aniso}).

\subsection{Relation to previous work}
\label{sec:prev}

In the waveguides written so far in the volume of $\beta$-BBO (Sec.~\ref{sec:intro}), the laser-modified tracks surround an unmodified guiding region~\cite{Li2017BBO,Waidhas2025}; in the present gratings, the modified region itself is the optical element. Sub-100~fs processing of $\beta$-BBO is not new in itself: surfaces have been ablated with pulses as short as 50~fs~\cite{LiSurface2007,Romero2008}, and SH light has been diffracted by laser-written surface gratings~\cite{LiSurface2007}. Here, the grating is formed inside the crystal, leaving both surfaces unchanged. To our knowledge, a systematic comparison of sub-100~fs and approximately 240~fs pulses for writing internal phase gratings in $\beta$-BBO has not been reported; the present work establishes how pulse duration affects the onset of measurable diffraction, the processing window, structural damage, and diffraction efficiency.

In LiNbO$_{3}$, the opposite trend was found at 800~nm: at a fixed pulse energy of 0.2~\si{\micro\joule}, no permanent modification was obtained below 100~fs~\cite{Burghoff2007}, and neither waveguides nor damage tracks were obtained with pulses of up to 120~fs at 250--800~nJ, whereas the lowest losses were obtained with pulses of about 1~ps~\cite{Nejadmalayeri2006}. Both studies attributed this to nonlinear absorption of the short pulses before the focus. The origin of the difference from $\beta$-BBO is not established by the present experiments.

\subsection{Outlook: photonic crystals inside nonlinear crystals}
\label{sec:outlook}

The present single-layer gratings ($\Lambda=4$~\si{\micro\meter}) show that femtosecond writing can produce substantial optical modulation inside $\beta$-BBO without visible cracking: in the model of Sec.~\ref{sec:asym}, $\Delta n$ ranges from about $1\times10^{-3}$ near the onset to (5--6)$\times10^{-3}$ at the highest pulse energy ($\Delta nL=175$--205~nm). This covers the modulation amplitudes of approximately $4\times10^{-4}$--$2\times10^{-3}$ that, with transverse periods near 2.5~\si{\micro\meter}, are predicted to reduce the spatial walk-off of SHG in $\beta$-BBO~\cite{Aleksandravicius2026PRA}; the period written here is larger. In Laue-geometry photonic crystals (Sec.~\ref{sec:intro}), demonstrated in fused silica with transverse periods of 4~\si{\micro\meter} and longitudinal periods of several tens of micrometers~\cite{Aleksandravicius2024OLT,Aleksandravicius2025OE}, the grating strength of the individual layers determines the coupling between the propagating waves~\cite{Aleksandravicius2025OE}; for the present gratings, it is $\nu=\pi\Delta nL/\lambda_{\mathrm{pr}}\approx0.1$ near the onset and $\nu\approx1$ at the highest pulse energy.

Such structures will require controlled stacking of layers, shorter transverse periods, and measurements of the modification length, index contrast, and angular diffraction response. For frequency conversion, the propagation losses must also remain well below 1~cm$^{-1}$ over a few millimeters, and the quadratic susceptibility must be preserved or modified in a controlled way~\cite{Aleksandravicius2026PRA}.

\section{Conclusion}

Femtosecond laser writing inside nonlinear optical crystals is pursued worldwide for waveguides, volume gratings and nonlinear photonic crystals. Damage, stress and cracking commonly leave only a narrow range of usable writing parameters. This is acute in $\beta$-BBO, a crystal widely used for frequency conversion, where laser writing has so far yielded mainly waveguides and surface-relief gratings. We report, to our knowledge, the first volume phase gratings written inside $\beta$-BBO and establish how pulse duration changes the usable writing regime, which damage-threshold studies leave open.

Reducing the writing pulse duration from 240 to 60~fs at 1030~nm, with the other writing parameters unchanged, substantially improves direct laser inscription in bulk $\beta$-BBO: the processing window, expressed by $R_{\mathrm{use}}$, widens from approximately 3.8 to at least 17.5 (midpoint onsets), and the maximum first-order diffraction efficiency of a single internal grating increases from 12.8\% to 44.0\% at 632.8~nm. The 60~fs gratings are more uniform, their diffraction efficiency increases monotonically with the writing energy, and their first orders are strongly unequal at normal incidence, which indicates modified zones longer than the focal depth of the writing beam and a diffraction regime between the thin and the Bragg limits. They also diffract the SH generated inside the crystal, with up to 48.6\% of the reference SH power in the $+1$ order, against at most 7.3\% for the 240~fs gratings, which are irregular and scatter more strongly.

These structures are a starting point for fabricating photonic crystals directly inside nonlinear optical materials, and also various waveguiding structures with a greater efficiency, with potential applications in controlling diffraction and nonlinear frequency conversion.

\appendix
\makeatletter
\renewcommand\@seccntformat[1]{Appendix~\csname the#1\endcsname:\quad}%
\makeatother
\renewcommand{\theequation}{A\arabic{equation}}
\setcounter{equation}{0}
\section{Coupled-wave estimate of the grating parameters}
\label{app:cw}

The grating is described by a sinusoidal index modulation of amplitude $\Delta n$ and length $L$, whose planes make an angle $\psi$ with the probe beam inside the crystal. In the paraxial approximation, the amplitudes $A_m$ of the diffraction orders obey the coupled-wave equations~\cite{KleinCook1967}
\begin{equation}
\frac{\mathrm{d}A_m}{\mathrm{d}z}=
-\mathrm{i}\,\frac{\pi\lambda_{\mathrm{pr}}}{n\Lambda^{2}}\,m\left(m-\frac{\psi}{\theta_{\mathrm{B}}}\right)A_m
+\mathrm{i}\,\frac{\pi\Delta n}{\lambda_{\mathrm{pr}}}\left(A_{m-1}+A_{m+1}\right),
\label{eq:cw}
\end{equation}
where $z$ is the coordinate along the beam and $\lambda_{\mathrm{pr}}$, $n$, $\Lambda$, and $\theta_{\mathrm{B}}$ are defined in Sec.~\ref{sec:asym}. Over the length $L$, the first term accumulates the phase $(Q_{\mathrm{KC}}/2)\,m(m-\psi/\theta_{\mathrm{B}})$, which vanishes for $m=+1$ at $\psi=\theta_{\mathrm{B}}$, and the second term the grating strength $\nu=\pi\Delta nL/\lambda_{\mathrm{pr}}$. Equation~(\ref{eq:cw}) gives the thin-grating efficiencies for $Q_{\mathrm{KC}}\rightarrow0$ and, for $Q_{\mathrm{KC}}\gg1$ and $\psi=\theta_{\mathrm{B}}$, the two-wave result $\eta=\sin^{2}\nu$~\cite{Kogelnik1969}. It was solved numerically for 15 orders, with the measured efficiencies referred to the power inside the crystal (uncoated faces, each reflecting 6.3\% at $n=1.67$).

The values that reproduce the pairs ($\eta_{+1}$, $\eta_{-1}$) measured for the 60~fs X gratings within 4\% are listed in Table~\ref{tab:cw}. For $\psi=0$, the first orders are equal and do not exceed 39\% in the range examined ($L\leq150$~\si{\micro\meter}, $\Delta nL\leq600$~nm). A grating as short as the confocal parameter cannot produce the measured asymmetry: for weak coupling, the ratio of the first orders is 1.3 for $L=12$~\si{\micro\meter} and $\psi=\theta_{\mathrm{B}}$. Inclinations of $4^\circ$ and more give a second order of at least 9\% at 1.57~\si{\micro\joule}, stronger than the $-1$ order, which is not observed (Fig.~\ref{fig:de}(e)). For the 240~fs gratings, the model gives $\Delta nL\approx80$--$90$~nm at their largest efficiency and, at equal pulse energy below 0.55~\si{\micro\joule}, shorter zones than for the 60~fs gratings (9--26~\si{\micro\meter} against 22--33~\si{\micro\meter} for $\psi=\theta_{\mathrm{B}}$); these values are less certain, because scattering is not part of the model.

A thin grating with an asymmetric index profile can also direct more light into one first order. For the pair measured at 1.57~\si{\micro\joule}, this requires a peak-to-valley phase excursion close to 3~rad, an optical-path excursion of nearly 300~nm. Over 12~\si{\micro\meter}, this is an index change of about 0.024; with the index changes reported for $\beta$-BBO~\cite{Li2017BBO}, the zones would be at least 40~\si{\micro\meter} long.

\begin{table}[ht]
\centering
\caption{Parameters of the inclined sinusoidal grating, Eq.~(\ref{eq:cw}), that reproduce $\eta_{\pm1}$ of the 60~fs X gratings.}
\label{tab:cw}
\small
\begin{tabular}{@{}lcc@{}}
\toprule
 & $\psi=\theta_{\mathrm{B}}/2\approx1.4^\circ$ & $\psi=\theta_{\mathrm{B}}\approx2.7^\circ$ \\
\midrule
$L$ at the onset, 0.13~\si{\micro\joule} (\si{\micro\meter}) & 23 & 16 \\
$L$ at 0.55~\si{\micro\joule} and above (\si{\micro\meter}) & 39--45 & 30--34 \\
$Q_{\mathrm{KC}}$ at 0.55~\si{\micro\joule} and above & 5.8--6.8 & 4.5--5.0 \\
$\Delta nL$ at the onset (nm) & 24 & 23 \\
$\Delta nL$ at 2.01~\si{\micro\joule} (nm) & 203 & 175 \\
$\nu$ at 2.01~\si{\micro\joule} & 1.01 & 0.87 \\
$\Delta n$ at 2.01~\si{\micro\joule} & $5.2\times10^{-3}$ & $5.8\times10^{-3}$ \\
\bottomrule
\end{tabular}
\end{table}

\begin{backmatter}
\bmsection{Funding}
Research Council of Lithuania (LMTLT) (S-MIP-24-10); Ministry of Education, Science and Sports of the Republic of Lithuania, ``Universities' Excellence Initiative'' (S-A-UEI-23-6); Ministerio de Ciencia, Innovaci\'on y Universidades (PID2022-138321NB-C21).

\bmsection{Acknowledgments}
D.G., E.A., K.S.\ and G.K.\ acknowledge funding from the Research Council of Lithuania (LMTLT), ArtPM project, agreement No.\ S-MIP-24-10. I.M.\ and S.R.P.\ acknowledge the ``Universities' Excellence Initiative'' programme by the Ministry of Education, Science and Sports of the Republic of Lithuania under the agreement with the Research Council of Lithuania (project No.\ S-A-UEI-23-6). K.S.\ was also supported by the Spanish Ministry of Science, Innovation and Universities (MICINN) under the project PID2022-138321NB-C21. S.J.\ is grateful for a research stay at the Laser Research Center, Vilnius, in 2025. The authors thank $n_{2}$-Photonics GmbH for providing the MIKS1\_S multipass-cell compression module.

\bmsection{Use of generative AI}
During the preparation of this work, the authors used Claude Opus 5.5 and Claude Fable 5.2 (Anthropic)~\cite{ClaudeOpus55,ClaudeFable52} to revise/consolidate/reorder passages of the text and check them against the cited sources; to write the scripts that reduce and visualize the measured data, annotate the authors' images, and compute the coupled-wave model of Appendix~\ref{app:cw}; and to write the POV-Ray scenes of Fig.~\ref{fig:problem}. All measured data, micrographs and photographs are original; none were generated with these tools. The authors validated the scripts and their outputs, reviewed and edited the content, and take full responsibility for the publication's content. This statement follows arXiv's policy on generative AI~\cite{arXivAIPolicy}. Under the developer's terms of service~\cite{AnthropicConsumerTerms,AnthropicCommercialTerms}, its rights in the outputs, if any, are assigned to the user, and the terms place no restriction on their publication; its usage policy~\cite{AnthropicUsagePolicy} requires that AI-assisted work be attributed, which this statement does.

\bmsection{Disclosures}The authors declare no conflicts of interest.
\bmsection{Data availability} Data underlying the results presented in this paper are available from the authors upon reasonable request.

\bmsection{Author contributions}
\textbf{E.\ Aleksandravi\v{c}ius:} investigation, methodology, formal analysis, visualization, writing - original draft.
\textbf{G.\ Kontenis:} investigation, software, formal analysis, visualization, validation, writing - review and editing.
\textbf{I.\ Me\v{s}k\.elait\.e:} investigation, validation, writing - review and editing.
\textbf{R.\ Budriunas:} resources, conceptualization.
\textbf{S.\ Rek\v{s}tyt\.e Paipulien\.e:} validation, writing - review and editing.
\textbf{S.\ Juodkazis:} conceptualization, writing - review and editing.
\textbf{K.\ Staliunas:} conceptualization, project administration, funding acquisition, writing - review and editing.
\textbf{D.\ Gailevi\v{c}ius:} conceptualization, methodology, supervision,  writing - original draft, data curation, visualization, writing - review and editing.
\end{backmatter}
\bibliographystyle{unsrtnat}
\bibliography{refs}
\end{document}